\documentclass[letterpaper,10pt]{article}
\usepackage{iftex}
\ifPDFTeX
  \pdfoutput=1
\else
  \usepackage[T1]{fontenc}
\fi
\usepackage{opticameet3}
\renewcommand\title[1]{\noindent\makebox[\textwidth][c]{\parbox{0.9\textwidth}{\noindent%
   \LARGE\bf\begin{center}#1\end{center}\rm}}\vskip.1in\rm\normalsize}

\usepackage{cite}
\usepackage{multicol}
\usepackage{amsmath,amssymb,amsfonts}
\usepackage{graphicx}
\usepackage{textcomp}
\usepackage{xcolor}
\usepackage{caption}
\usepackage[colorlinks=true,bookmarks=false,citecolor=blue,urlcolor=blue]{hyperref}
\copyrightyear{2027}
\makeatletter
\def\ps@firstpage{%
  \let\@mkboth\@gobbletwo
  \let\@oddhead\@empty
  \def\@oddfoot{\hfil\footnotesize\textit{This is a preprint of a paper accepted at the Optical Fiber Communication Conference (OFC) 2027.}\hfil}%
  \let\@evenhead\@empty
  \let\@evenfoot\@oddfoot
}
\makeatother
\begin{document}
\thispagestyle{firstpage}

\title{Vessel Speed and Course from Single Subsea Telecom Fiber Using a Dual-Component Velocity Network}%
\vspace{-3mm}
\author{Agastya Raj\textsuperscript{(1)},
Tian Tian\textsuperscript{(1)},
Marco Ruffini\textsuperscript{(1)}}
\vspace{-1mm}
\address{
\textsuperscript{(1)} School of Computer Science and Statistics, IRIS Research Group, Trinity College Dublin, Ireland}
\vspace{-1mm}
\email{\href{mailto:Agastya.Raj@tcd.ie}{\textcolor{blue}{Agastya.Raj@tcd.ie}}}
\vspace{-5mm}
\begin{abstract}
We present a DAS-based ML framework that estimates vessel speed and course from a subsea telecom fiber without AIS. Over 23 test days, it achieves median errors of 0.57~m/s and 4.0$^\circ$ across 286 vessels.
\end{abstract}
\vspace{-2mm}

\section{Introduction}
\vspace{-2mm}
Subsea telecom cables carry over 95\% of intercontinental data traffic, and vessels anchoring or trawling above them are the main cause of cable faults~\cite{seascan}. Operators monitor vessel traffic through the Automatic Identification System (AIS), which relies on each vessel reporting its own position. On one monitored North Sea cable, about 70\% of recorded incidents had no associated AIS record~\cite{waagaard}. Distributed acoustic sensing (DAS) measures acoustic signals at thousands of positions along the cable and detects vessels whether or not they transmit AIS. On the Irish Sea cable studied here, the Sea-Scan detector achieves 97.8\% detection of vessel crossings~\cite{seascan}. However, a detection gives only the time and position of the crossing. Vessel speed and course are needed to distinguish passing traffic from a vessel slowing down over the cable, as trawling and anchor-dragging vessels do. 

Vessel speed has previously been estimated from DAS. Physics-based studies recover a Doppler speed or invert a forward model of the vessel signal for one or two transits per study~\cite{rivet,martins}. Beamforming along a single fiber tracks one vessel in two dimensions~\cite{mejias}, while other studies resolve the side of the cable with the AIS track~\cite{paap}. Machine-learning (ML)-based methods scale to tens of thousands of passages, but classify motion into coarse classes, such as high/low speed and direction of travel~\cite{daship}. Thus, a framework that estimates vessel speed and course from a single telecom fiber without AIS input, evaluated across hundreds of vessels, is still missing.

In this paper, we present a framework based on the Dual-Component Velocity Network (DCV-Net) that estimates the speed over ground and the course relative to the cable of each vessel detected on an operational subsea telecom cable, using only the DAS envelope around its crossing. We show that the acoustic footprint of a crossing carries both components of the vessel velocity (Fig.~\ref{fig:one}). Its tilt in the time--distance plane gives the along-cable speed, and the ratio of its width along the cable to its duration scales with the cross-cable speed. DCV-Net is a convolutional neural network (CNN)-based model that reads both components from a single 10~min $\times$ 4~km envelope patch and combines them into the speed over ground and course of each vessel. Using 33 days of DAS measurements from a 120~km cable across the Irish Sea, we train the network on 10 days and test the framework on 23 other days. We achieve median speed-over-ground and course errors of 0.57~m/s and 4.0$^\circ$ across 286 vessels on the test set.
\vspace{-2mm}

\section{Experimental Setup}
\vspace{-1mm}
The experiment was conducted on the Emerald Fibre Bridge Link (EFBL), an operational subsea telecom cable connecting Dublin and North Wales~\cite{seascan,icton}. Following a 12~km terrestrial section, 3,409 DAS channels cover approximately 104~km offshore at water depths of 16--120~m. The monitored section includes the Dublin--Holyhead ferry routes at cable distances of 88--100~km (Fig.~\ref{fig:one}(a)). DAS measurements were acquired on a single fiber using an OptoDAS interrogator from Alcatel Submarine Networks (ASN), with a sampling rate of 625~Hz, a gauge length of 61.28~m, and a channel spacing of 30.64~m. Measurements from 18 April to 20 May 2025 span 33 days, along a corridor carrying about 700 AIS-reporting vessels per week~\cite{icton}. Signal envelopes are computed in three sub-bands (4--16, 16--32, and 32--64~Hz) and the full 4--64~Hz band, then decimated to 6.25~Hz. AIS provides the training labels and evaluation references. DCV-Net takes only DAS envelopes as input.
\vspace{-2mm}

\section{Modeling Framework}
\vspace{-1mm}

\begin{figure}[t]
\centering
\includegraphics[width=\linewidth]{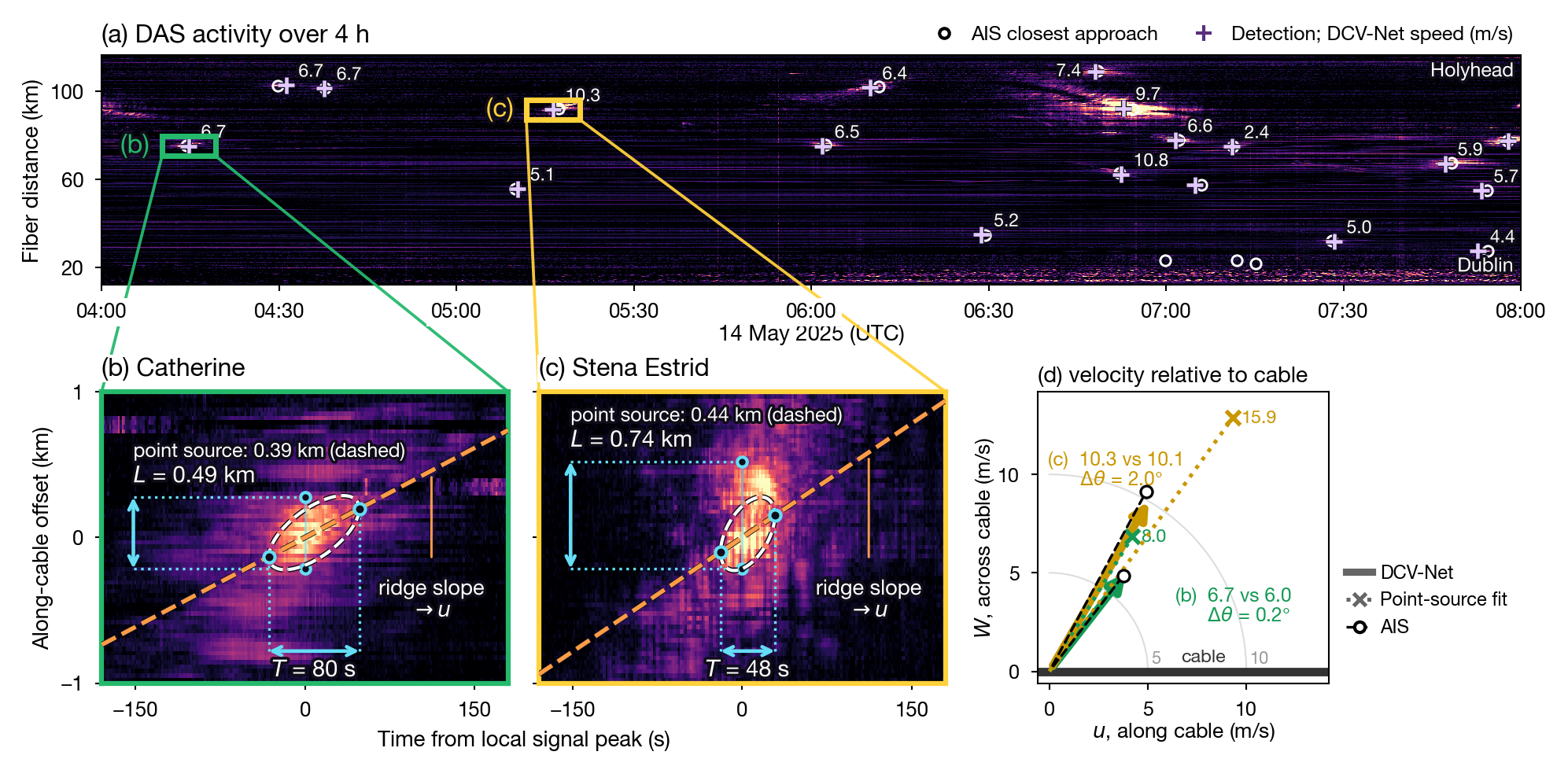}
\vspace{-5mm}
\caption{(a) Channel-normalized DAS activity over 4~h (4--64~Hz envelope), with detected crossings and DCV-Net speeds in m/s. (b, c) Catherine and Stena Estrid, centered on the local signal peak. Orange dashed guides have DCV-Net's along-cable slope $\hat u$; $L$ is measured at peak time and $T$ along the guide, 12~dB below the smoothed peak. White dashed: range contour of a point source (Eq.~(\ref{eq:range})) with the AIS cross-cable speed, lasting $T$. (d) Velocity relative to the cable from DCV-Net (arrows), the Point-source fit (dotted, $\times$, speed in m/s) and AIS (circles); labels give DCV-Net against AIS speed and the course error.}
\label{fig:one}
\vspace{-3mm}

\centering
\includegraphics[width=\linewidth]{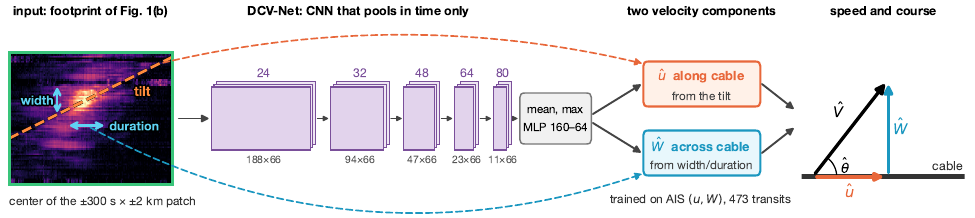}
\vspace{-5mm}
\caption{DCV-Net Architecture. The input patch (Fig.~\ref{fig:one}(b), center shown) passes through a CNN that pools only in time, followed by a two-output neuron giving the along-cable speed $\hat u$ and the cross-cable speed $\hat W$. The design lets $\hat u$ depend on the footprint tilt, and $\hat W$ on footprint width and duration. Together, they give the speed over ground $\hat V$ and course $\hat\theta$. Maps: time bins $\times$ channels; above: filters.}
\label{fig:model}
\vspace{-5mm}
\end{figure}

\textbf{Physical Basis.} A vessel crossing produces a localized footprint in a DAS waterfall plot, which displays signal strength against time and position along the fiber (Fig.~\ref{fig:one}(b, c)). The slope of the strongest-signal ridge provides a cue to along-cable velocity $u$. Footprint width $L$ provides the spatial scale but can vary with vessel size, so duration alone cannot determine cross-cable speed $W$. For the same $L$, a shorter duration $T$ along the ridge indicates a faster crossing. For a steady source moving at constant velocity across a locally straight cable at constant water depth $h$, the vessel-to-fiber range is 
\vspace{-1mm}
\begin{equation}
R^2(\tau,\Delta x)=h^2+(u\tau-\Delta x)^2+W^2\tau^2,
\label{eq:range}
\end{equation}
\vspace{0mm}
where $\tau$ is time from the crossing and $\Delta x$ is the along-cable offset from the crossing point. If received signal strength depends only on range and decreases with it, the footprint width $L$ at the crossing and duration $T$ along the ridge satisfy $W=L/T$, independently of source level.

In field data, however, the vessel's radiation pattern, propagation, background noise, fiber coupling, and neighboring vessels can all distort the footprint. In our measurements, 38 of the 54 crossings analyzed on 14 May had peak signals at least 14~dB above background and measured widths and durations fully contained within the analysis window. For these crossings, $L/T$ correlated with AIS cross-cable speed ($r=0.65$) but typically overestimated it, with a median relative error of $+48\%$. This bias shows that directly applying the idealized relationship does not provide accurate cross-cable speed estimates for these field measurements, motivating a physics-informed machine-learning approach to account for effects omitted by the idealized model.

\textbf{Modeling Pipeline.} DCV-Net learns the mapping from DAS footprints to the two velocity components~(Fig.~\ref{fig:model}). The Sea-Scan detector~\cite{seascan} supplies the crossing time and position, around which we extract a window spanning $\pm$300~s and $\pm$2~km. Five input maps comprise background-removed envelopes in four frequency bands, together with the full-band envelope before background removal. This provides complementary views of the footprint, as attenuation increases with frequency and different vessel types radiate most strongly in different bands. Background removal emphasizes the vessel passage, while the uncorrected full-band map retains the original signal-level information.

The network consists of a convolutional feature extractor, global pooling, and a multilayer perceptron~(MLP). An initial stride-2 convolution halves both axes. Four convolutional blocks then downsample only in time, so the channel axis, along which both the ridge position and the width $L$ are read, keeps its resolution, while the long time axis is condensed into the duration cue. Global mean and maximum pooling summarize the average and strongest learned responses, making the estimate insensitive to where the footprint lies in the patch, and the MLP maps them to along-cable velocity $\hat u$ and cross-cable speed $\hat W$. Both estimates use shared features from the full footprint, without explicitly extracting its ridge, width, or duration.

These components give speed over ground $\hat V=\sqrt{\hat u^2+\hat W^2}$ and course relative to the cable $\hat\theta=\operatorname{atan2}(\hat W,\hat u)$. In the range-only model, vessels with the same along-cable motion and cross-cable speed can produce identical footprints while crossing in opposite cross-cable directions. Thus, the estimate describes how fast the vessel crosses but cannot determine which way it crosses.

\textbf{Model Training:} Of the 33 days, 10 are used for training and 23 for testing. DCV-Net is trained on 473 transits from the training days with AIS-derived labels, using Huber losses on $(u, W)$, the speed over ground and the closest-approach range. So that the network learns vessel motion rather than the signatures of individual vessels, we split the training dataset into five folds grouped by vessel and train one model per fold~(five seeds each, AdamW). A test transit of a vessel seen in training is estimated only by the fold that excludes it.

\vspace{-3mm}

\section{Inference and Results}\label{sec:res}
\vspace{-1mm}

\textbf{Baselines and Evaluation Method:} We compare DCV-Net with two benchmark physics-based methods: (i) the Point-source fit, which fits Eq.~(\ref{eq:range}) to the envelope of each transit with an isotropic source at the water depth from bathymetry, following~\cite{martins}; and (ii) Tonal Doppler, which fits the Doppler shift of the machinery tones of each transit, following~\cite{rivet}. All methods use the same training data for calibration. 

We evaluate the framework on 705 AIS-matched detected transits of 286 unique vessels over the 23 test days.
The estimated speed over ground is compared with the AIS-reported speed, and course is measured relative to the cable axis. Since speed and course are both computed from $\hat u$ and $\hat W$, we also report the error of each component. 

\begin{figure}[t]
\centering
\makebox[\linewidth][c]{\includegraphics[width=7in]{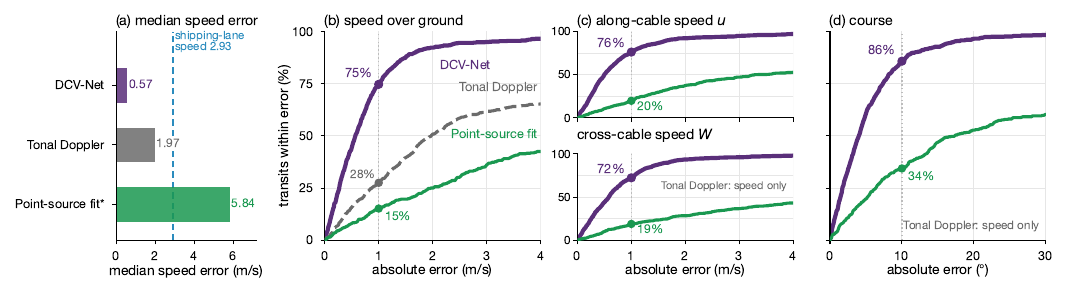}}
\vspace{-5mm}
\caption{DCV-Net and physics baselines. (a) Median Errors of all models (dashed: assigning each transit the typical speed of its shipping lane.). (b) Cumulative Distribution Function~(CDF) of Speed over ground; (c) CDFs of along-cable velocity (top) and cross-cable speed (bottom); (d) CDF of course. CDF curves in (b)--(d) show the share of transits within each error threshold, counting transits without an estimate as errors.}
\label{fig:three}
\vspace{-5mm}
\end{figure}

\textbf{Speed:} Fig.~\ref{fig:three} compares DCV-Net with the two physics-based methods. A key advantage of DCV-Net is that it returns an estimate for every transit, whereas the Point-source fit converges on 63\% of transits, failing when the footprint is too weak to initialise the fit or the fit stops at a parameter bound, and Tonal Doppler estimates 70\%, as it requires a detectable machinery tone. Treating transits without an estimate as errors, DCV-Net achieves a median speed-over-ground error of 0.57~m/s, against 1.97~m/s for Tonal Doppler and 5.84~m/s for the Point-source fit (Fig.~\ref{fig:three}(a)). 

Fig.~\ref{fig:three}(b--d) shows the error distributions. DCV-Net places 75\% of transits within 1~m/s of the AIS speed over ground, against 28\% for Tonal Doppler and 15\% for the Point-source fit (Fig.~\ref{fig:three}(b)), with median errors of 0.50 and 0.58~m/s for the along- and cross-cable components (Fig.~\ref{fig:three}(c)).

\textbf{Course:} DCV-Net also estimates the course accurately, with a median error of 4.0$^\circ$ relative to the cable, and places 86\% of transits within 10$^\circ$, against 34\% for the Point-source fit (Fig.~\ref{fig:three}(d)). Tonal Doppler is not compared, as Doppler shift depends only on how fast the range to the fiber changes, which gives the speed but not the course.

To verify that DCV-Net does not simply learn the typical behaviour of the shipping lanes, we also compare it against assigning each transit the typical speed and course of its shipping lane (the median AIS speed/course of training-day transits crossing within 5~km), which gives median errors of 2.93~m/s and 13.9$^\circ$ for speed and course, against 0.57~m/s and 4.0$^\circ$ for DCV-Net.

\vspace{-2mm}
\section{Conclusions}
\vspace{-2mm}
We present a framework that estimates the speed over ground and course of each detected vessel from a single subsea telecom fiber, using DCV-Net that reads both velocity components from the acoustic footprint of each crossing. On 23 test days, it achieves median speed and course errors of 0.57~m/s and 4.0$^\circ$ across 286 vessels, offering cable operators a potential tool to monitor dark vessels.

\vspace{1mm}
{\footnotesize
\noindent\textbf{Acknowledgments.} Work supported by CELTIC-NEXT SUSTAINET-Advance project Enterprise Ireland grant IR-2025-0075, Research Ireland (RI) grants 24/FIP/DO/13340 (Sea-Scan) and 23/RC/13506 (RINN AI).}
\vspace{-4mm}

\begin{multicols}{2}

\end{multicols}
\end{document}